\documentclass[aps,twocolumn,groupedaddress,amssymb]{revtex4}
\usepackage{latexsym}
\usepackage{amsbsy}
\usepackage{amsmath}
\usepackage{graphicx}
\usepackage{xcolor}
\usepackage{bm}
\usepackage{hyperref} 
\usepackage[capitalise]{cleveref} 
\hypersetup{
    colorlinks=true,
    linkcolor=black,
    urlcolor=blue,
    citecolor=blue
}
\usepackage{nameref}  

\begin{document}

\author{Nazma Firdosh\textsuperscript{1}}
\author{Vipin Nagpal\textsuperscript{1}}
\author{ Sambit Jena\textsuperscript{2}}
\author{Saurav Sachin\textsuperscript{1}}
\author{ Tanay Nag\textsuperscript{3}}
\author{ Banasree Sadhukhan\textsuperscript{2}}
\author{Sujit Manna\textsuperscript{1}}
\altaffiliation{Contact author:smanna@physics.iitd.ac.in} 

\affiliation{\textsuperscript{1}Department of Physics, Indian Institute of Technology Delhi, Hauz Khas, New Delhi 110016, India}
\affiliation{\textsuperscript{2}Department of Physics, Ecole Centrale School of Engineering,
Mahindra University, Hyderabad, Telangana 500043, India}
\affiliation{\textsuperscript{3}Department of Physics, BITS Pilani-Hyderabad Campus, Telangana 500078, India}

\preprint{APS/123-QED}

\title{Electronic Structure and Transport Properties of the Dual-Topological Semimetal GeSb$_4$Te$_4$}

\date{\today}

\begin{abstract}
GeSb$_4$Te$_4$ is a recently predicted dual-topological semimetal in which a strong ${Z}_2$ topological phase protected by time-reversal symmetry coexists with a crystalline topological phase protected by mirror-reflection symmetry. Despite this theoretical prediction, its experimental realization and the corresponding real-space surface structure and electronic transport properties remain largely unexplored. Here, we use scanning tunneling microscopy (STM) to image the cleaved surface of GeSb$_4$Te$_4$ single crystals which reveals an atomically ordered Te-terminated surface with a well-defined hexagonal atomic arrangement. Our magnetotransport measurements reveal weak antilocalization, well described by the Hikami–Larkin–Nagaoka model, with a phase-coherence length of $\sim 180$ nm at 2 K. Its temperature dependence follows $L_\phi \propto T^{-0.62}$, consistent with dephasing dominated by electron–electron interactions. The Shubnikov–de Haas oscillations with a Berry phase close to $\pi$ and long phase-coherence length reveal signatures of quantum coherent transport in GeSb$_4$Te$_4$. An unconventional low-field Hall response also emerges below approximately 20~K. Angular-dependent measurements demonstrate twofold-symmetric anisotropic magnetoresistance and a planar Hall effect. Additionally, our first-principles calculations, supported by effective model Hamiltonian analysis, establish the coexistence of strong $Z_2$ and mirror Chern topological phases in GeSb$_4$Te$_4$, by characterizing the distinct time-reversal and mirror-symmetry-protected Dirac surface states. 

\end{abstract}

\maketitle

\section{Introduction}

Layered chalcogenides containing heavy elements have attracted considerable attention because of the rich interplay among strong spin--orbit coupling, structural complexity and electronic structure \cite{kim2010, MBi2Te4, pbchalcogenide, GeSbTe, Dualtopologicalphases, EB1, Criticality}. Among them, the XSb$_4$Te$_4$ (X = Ge, Sn, Pb) family has been extensively investigated because of its remarkable phase-change properties \cite{phasechangememory, tiphasechange, phasechange2, phasechange3} and widespread applications in nonvolatile memory technologies \cite{Nurmamattopologicalphasechange, vdwti, liu2015crystal}. Beyond their technological importance, recent first-principles calculations have predicted that this family with strong spin-orbit coupling strength may host dual topological phases supported by time-reversal symmetry and crystalline symmetry. This allows these compounds to be placed among a new class of materials in which topology, crystal symmetry and electronic transport are intrinsically intertwined \cite{li2019first, BosnarTheory, bandinversion}. These theoretical predictions have stimulated growing interest in understanding whether the predicted nontrivial electronic structure manifests itself in experimentally accessible physical properties.

GeSb$_4$Te$_4$ is an interesting member of the XSb$_4$Te$_4$ family with a distinctive layered crystal structure. It crystallizes in a trigonal 9$P$-type structure with the space group $P\bar{3}m1$ \cite{structure}. The experimentally determined lattice parameters are $a=4.2466$ Å and $c=17.483$ Å. It comprises alternating GeSb$_2$Te$_4$ septuple layers and corrugated A7-type Sb bilayers stacked along the crystallographic $c$-axis \cite{structure, structure2}. The septuple layers consist of rocksalt-type blocks, whereas the Sb bilayers exhibit a structural arrangement similar to that of elemental antimony. Although van der Waals-like gaps separate the building blocks, the interfaces exhibit partial covalent character, as evidenced by the relatively short interlayer Sb--Te distance of 3.497(3) Å \cite{structure}. The presence of heavy Sb and Te atoms gives rise to substantial spin--orbit coupling \cite{spin}, while the layered crystal structure naturally favors anisotropic electronic transport \cite{anisotropictransport, bandstructuremapping}. Furthermore, intrinsic vacancies and antisite defects are unavoidable in Ge--Sb--Te compounds \cite{defectsgete, pointdefects, decompositiongst}. These can significantly modify the local electronic environment, influence carrier scattering and affect the realization of the theoretically predicted electronic states \cite{roleofsbteratio, Nurmamattopologicalphasechange}.
Electronic structure calculations incorporating spin--orbit coupling predict GeSb$_4$Te$_4$ to be a semimetal with both a strong $Z_2$ topological invariant of $(1;000)$ and a nonzero mirror Chern number of 2 \cite{BosnarTheory}. The calculations further predict topological surface states for both Sb-bilayer-terminated and septuple-layer-terminated (0001) surfaces. These characteristics make GeSb$_4$Te$_4$ an attractive platform for investigating the interplay between crystal structure, electronic transport and topological surface phenomena.

Earlier experimental investigations reported metallic temperature-dependent electrical conductivity in GeSb$_4$Te$_4$~\cite{structure}. Recent first-principles calculations suggest the possibility of electronic states protected by distinct symmetries, namely time-reversal and crystalline symmetries. Studies on related Ge-Sb-Te-based compounds, such as GeSb$_2$Te$_4$ and Ge$_2$Sb$_2$Te$_5$, have provided insights into their electronic structures and topological characteristics~\cite{PRB, GeSbTe, kim2010, Nurmamattopologicalphasechange}. However, these findings cannot be directly extrapolated to GeSb$_4$Te$_4$ because of differences in their structural stacking and chemical composition. In particular, the extent to which the predicted topological characteristics influence the experimentally accessible electronic transport properties of GeSb$_4$Te$_4$ remains an open question. The presence of strong spin--orbit coupling makes quantum interference phenomena, such as weak antilocalization (WAL), particularly interesting to investigate in this system~\cite{hikami1980spin, bergmann1984weak}. Furthermore, understanding the contributions of different electronic conduction channels, the nature of the Fermi surface and the phase coherence is essential for establishing its low-temperature transport characteristics. Thus, despite these theoretical predictions and initial experimental observations, a systematic understanding of the low-temperature magnetotransport properties of GeSb$_4$Te$_4$ is still lacking.  Addressing these aspects through complementary atomic-scale structural characterization and magnetotransport measurements is therefore important for establishing its electronic transport characteristics and examining their consistency with the predicted dual-topological electronic structure ~\cite{roushan2009}.

In this work, we investigate the structural, surface, and magnetotransport properties of GeSb$_4$Te$_4$ single crystals by combining crystallographic characterization, atomic-resolution scanning tunneling microscopy (STM), and systematic temperature-, magnetic-field-, and angle-dependent transport measurements. This comprehensive approach enables us to correlate the atomic-scale surface structure with the observed quantum transport phenomena, including weak antilocalization, Shubnikov–de Haas oscillations, and unconventional Hall and anisotropic magnetoresistance responses. In parallel, first-principles calculations and effective model Hamiltonian analysis are employed to investigate the bulk and surface electronic structures of GeSb$_4$Te$_4$ single crystals. Thus, identifying the symmetry characteristics of the associated electronic states. By considering the experimental and theoretical results together, this work develops a broader understanding of the crystal structure, symmetry-protected electronic states and magnetotransport behaviour of GeSb$_4$Te$_4$.


\begin{figure*}[t]
\centering
  \includegraphics[width=0.8\linewidth]{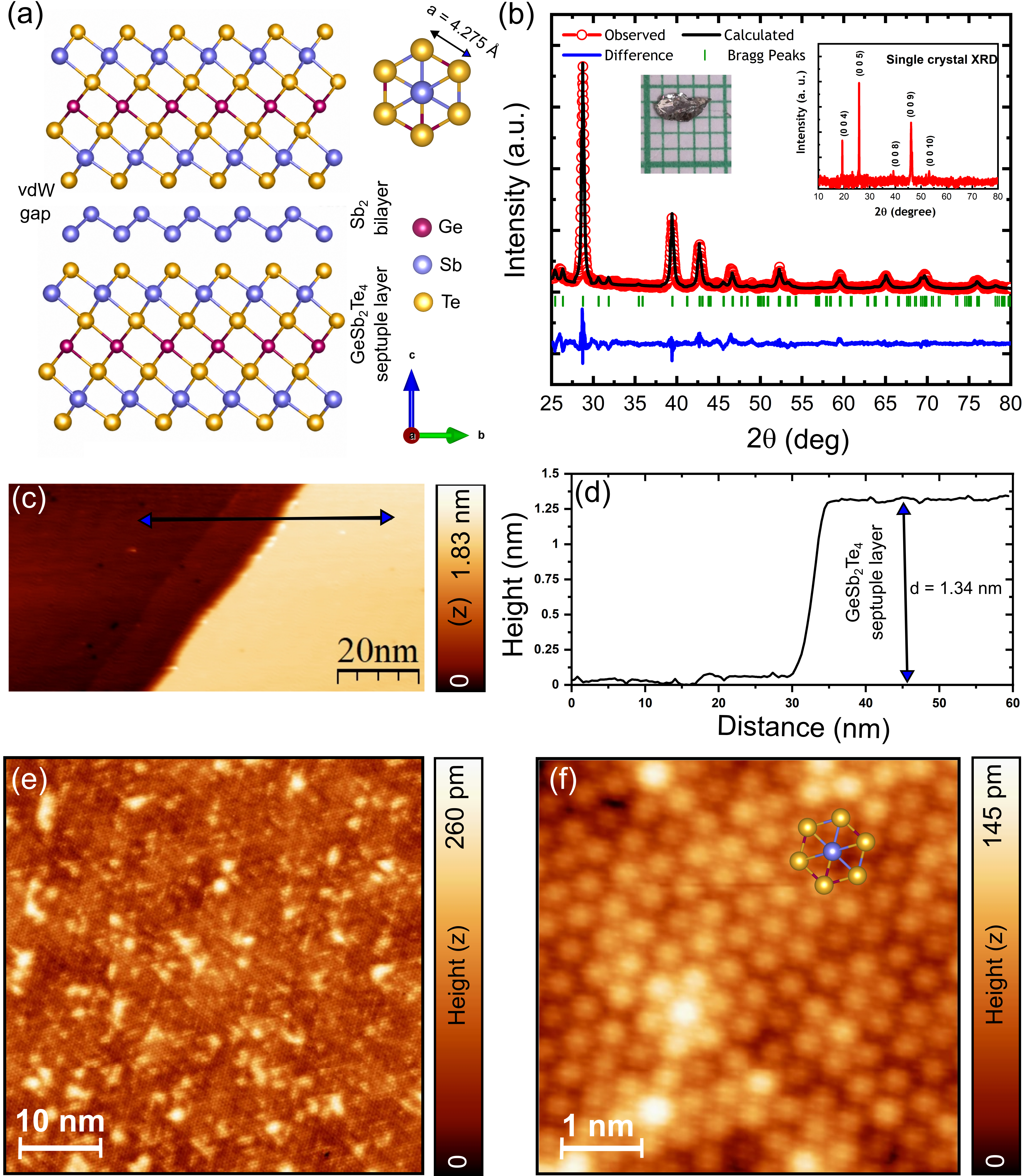}
  {\caption{(a) Crystal structure of GeSb$_4$Te$_4$ showing the GeSb$_2$Te$_2$ block and Sb$_2$ bilayer. Right side: Top view of GeSb$_4$Te$_4$. (b) Rietveld-refined powder XRD pattern of ground single crystals ($\chi^2$ $\sim$ 4.4). The inset depicts the single-crystal XRD pattern showing the (00l) planes. (c) Large-scale($100~\mathrm{nm} \times 50~\mathrm{nm}$) STM topographic image of the GeSb$_4$Te$_4$ surface showing a well-defined terrace edge. (d) Corresponding height profile along the blue arrow in (c), revealing a step height of approximately 1.34 nm, consistent with the thickness of a single septuple layer (SL). (e) high resolution STM topographic image ($50~\mathrm{nm} \times 50~\mathrm{nm}$) acquired on the Te-terminated surface ($U = 580~\mathrm{mV}$ and $I = 220~\mathrm{pA}$). (f) Atomically resolved STM topography ($10~\mathrm{nm} \times 10~\mathrm{nm}$) recorded on the Te-terminated surface at $U = 250~\mathrm{mV}$ and $I = 310~\mathrm{pA}$, revealing the surface atomic arrangement. 
}}
\end{figure*}

\section{Experimental observations}

\subsection{Experimental Details}

GeSb$_4$Te$_4$ single crystals were synthesized using the self-flux method. High-purity Ge and Te powders and Sb shots were mixed in proper stoichiometry. The homogenized mixture was pelletized and sealed in quartz tubes under a vacuum of approximately 10$^{-3}$ Pa. These tubes were then heated to 650°C and kept there for four hours to ensure complete mixing and homogenization. Following this, the tube was cooled slowly to 450°C at the rate of 1°C/hr, and further annealed at this temperature for 2 days. Then the tube was cooled down to room temperature. This resulted in the formation of plate-like, shiny crystals with typical dimensions of 5 mm × 4 mm × 2 mm, which exhibited easy exfoliation for subsequent characterization. The structural characterization was conducted using a PANalytical X’Pert X-ray diffractometer (XRD) equipped with Cu K$\alpha$ source ($\lambda$ = 1.5406 Å). Elemental composition and stoichiometry were confirmed by energy-dispersive X-ray (EDX) spectroscopy (Hitachi Table Top TM3000). Scanning tunneling microscopy (STM) measurements were done using a commercial (Unisoku) ultra-high vacuum (UHV) STM operated at liquid nitrogen temperature. To image the GST crystal surface, the sample was in-situ cleaved at a base pressure of $\sim\,10^{-10}$~mbar before transfer to the cold STM. All the imaging measurements were performed at 78 K using mechanically polished PtIr tips prepared using high-temperature flash heating. Magnetotransport measurements were performed using a Quantum Design Physical Property Measurement System (Dynacool), employing the standard four-probe configuration for electrical measurements.


\subsection{Crystal Structure and Atomic-Scale Surface Characterization}

The crystal structure of GeSb$_4$Te$_4$ consists of alternating GeSb$_2$Te$_4$ septuple layers and Sb$_2$ bilayers separated by van der Waals gaps, as illustrated in Fig.~1(a). To verify the phase purity and crystallographic structure of the synthesized crystals, powder x-ray diffraction (XRD) measurements were performed on ground single crystals. The Rietveld refinement for the powder XRD pattern shown in Fig.~1(b) confirms that the sample crystallizes in the trigonal crystal structure with the space group \(P\bar{3}m1\) (No. 164). The good agreement between the observed and calculated diffraction profiles, together with the low refinement parameter ($\chi^{2}\sim4.4$), demonstrates the high structural quality of the synthesized crystals. The inset of Fig.~1(b) displays the single-crystal XRD pattern, where only the $(00l)$ reflections are observed, indicating a preferred orientation along the crystallographic $c$ axis and confirming the layered nature of the material. 

To investigate the surface termination and atomic-scale structure of GeSb$_4$Te$_4$, single crystals were cleaved in situ under ultrahigh-vacuum conditions and STM measurements were performed on the freshly exposed surfaces. The large-scale STM topography in Fig. 1(c) reveals a well-defined step edge separating two terraces of the GeSb$_4$Te$_4$ surface. The corresponding height profile in Fig. 1(d) shows a step height of approximately 1.34 nm, consistent with the thickness of a single GeSb$_4$Te$_4$ septuple layer (SL). This observation provides direct real-space evidence of the layered crystal structure and confirms the presence of an SL-terminated surface. A high resolution topograph [Fig.~1(e)] reveals an atomically textured surface with spatially distributed variations in apparent height and contrast. The absence of prominent extended defects indicates a relatively well-ordered cleaved surface within a large single terrace. We achieve, to our knowledge, the first atomically resolved STM topograph on bulk GeSb$_4$Te$_4$. The atomic-resolution image [Fig.~1(f)] resolves a periodic arrangement of surface protrusions consistent with the hexagonal arrangement of atoms in the Te-terminated surface layer. The nearest-neighbor spacing, determined from the line profile along the direction marked in Fig.~S2(a, b), is approximately 0.42--0.43 nm, consistent with the in-plane lattice periodicity of GeSb$_4$Te$_4$. The corresponding fast Fourier transform (FFT) (Fig.~S2(c)) exhibits sixfold-symmetric diffraction spots, further confirming the hexagonal symmetry and well-defined lateral periodicity of the surface lattice. Superimposed on this periodic structure are spatial variations in the local STM contrast, which may reflect changes in the local electronic density of states associated with subsurface structural or chemical variations, including possible Ge/Sb site exchange within the layered structure. Such variations coexist with the clearly resolved surface periodicity, indicating that the local contrast inhomogeneity does not obscure the underlying crystalline order. Overall, the STM results establish the atomic-scale ordering and hexagonal surface symmetry of cleaved GeSb$_4$Te$_4$, providing a structural basis for investigating its electronic structure and magnetotransport properties.

\subsection{Low-temperature transport and quantum corrections}

Having established the crystallographic structure and atomic-scale surface order of GeSb$_4$Te$_4$, we turn to its electrical transport properties. Fig~2(a) shows the temperature dependence of the longitudinal resistivity, $\rho_{xx}(T)$, measured between 2 and 300~K in zero magnetic field. The resistivity decreases monotonically upon cooling, confirming the metallic nature of GeSb$_4$Te$_4$ throughout the investigated temperature range. No signatures of a metal--insulator transition are observed. To examine the dominant scattering mechanisms, we analyzed the resistivity using $\rho=\rho_0+bT$ at high temperatures and $\rho=\rho_0+bT^2$ at low temperatures. The high-temperature linear dependence is characteristic of electron--phonon scattering, whereas the low-temperature $T^2$ behavior is consistent with electron--electron scattering. Upon cooling, the temperature dependence gradually weakens as thermal scattering is progressively suppressed. A closer examination of the low-temperature region [inset of Fig.~S3(a)] reveals a subtle but reproducible deviation from the overall metallic behavior below approximately 8 K. The emergence of this feature after the suppression of phonon scattering suggests the presence of an additional low-temperature transport contribution. This can be caused by the surface-activated modes rather than the bulk modes \cite{PhysRevB.83.165440, PhysRevB.88.180405}. However, zero-field resistivity alone cannot unambiguously identify its microscopic origin. To clarify whether this behavior originates from quantum interference effects, magnetic-field-dependent transport measurements were subsequently performed.

To elucidate the microscopic origin of the low-temperature conductivity correction observed in $\rho_{xx}(T)$, we investigated the field-dependent longitudinal magnetoresistance (MR) with the magnetic field applied along the crystallographic $c$ axis ($B \parallel c$). As shown in Fig.~S3(b), the MR remains positive over the entire investigated field range and exhibits an almost perfectly symmetric field dependence about zero magnetic field. The magnitude of the MR increases continuously with increasing magnetic field without showing any sign of saturation up to 9 T, while its overall amplitude decreases systematically as the temperature increases.
A closer examination of the low-field region reveals a pronounced cusp centered at zero magnetic field. This cusp is clearly visible below approximately 20 K and progressively strengthens upon decreasing temperature. The strong temperature dependence of this low-field feature, together with its confinement to the vicinity of zero magnetic field, is a characteristic signature of weak antilocalization (WAL). Such behavior arises from the destructive quantum interference of time-reversed electronic trajectories in systems with strong spin--orbit coupling. The WAL is commonly observed in topological insulators \cite{PhysRevLett.103.246601, PhysRevLett.106.166805, PhysRevB.84.073109}, indicating the existence of time-reversal symmetry-protected topology in GeSb$_4$Te$_4$. 
The gradual suppression of the cusp with increasing temperature reflects the loss of electronic phase coherence caused by enhanced inelastic scattering. Thus, indicating that quantum interference dominates the low-field magneto-transport response of GeSb$_4$Te$_4$. To quantitatively characterize this quantum correction and extract the relevant coherence parameters, the low-field magnetoconductance was analysed using the Hikami--Larkin--Nagaoka (HLN) model.

\begin{figure*}[t]
\centering
\includegraphics[width=1\linewidth]{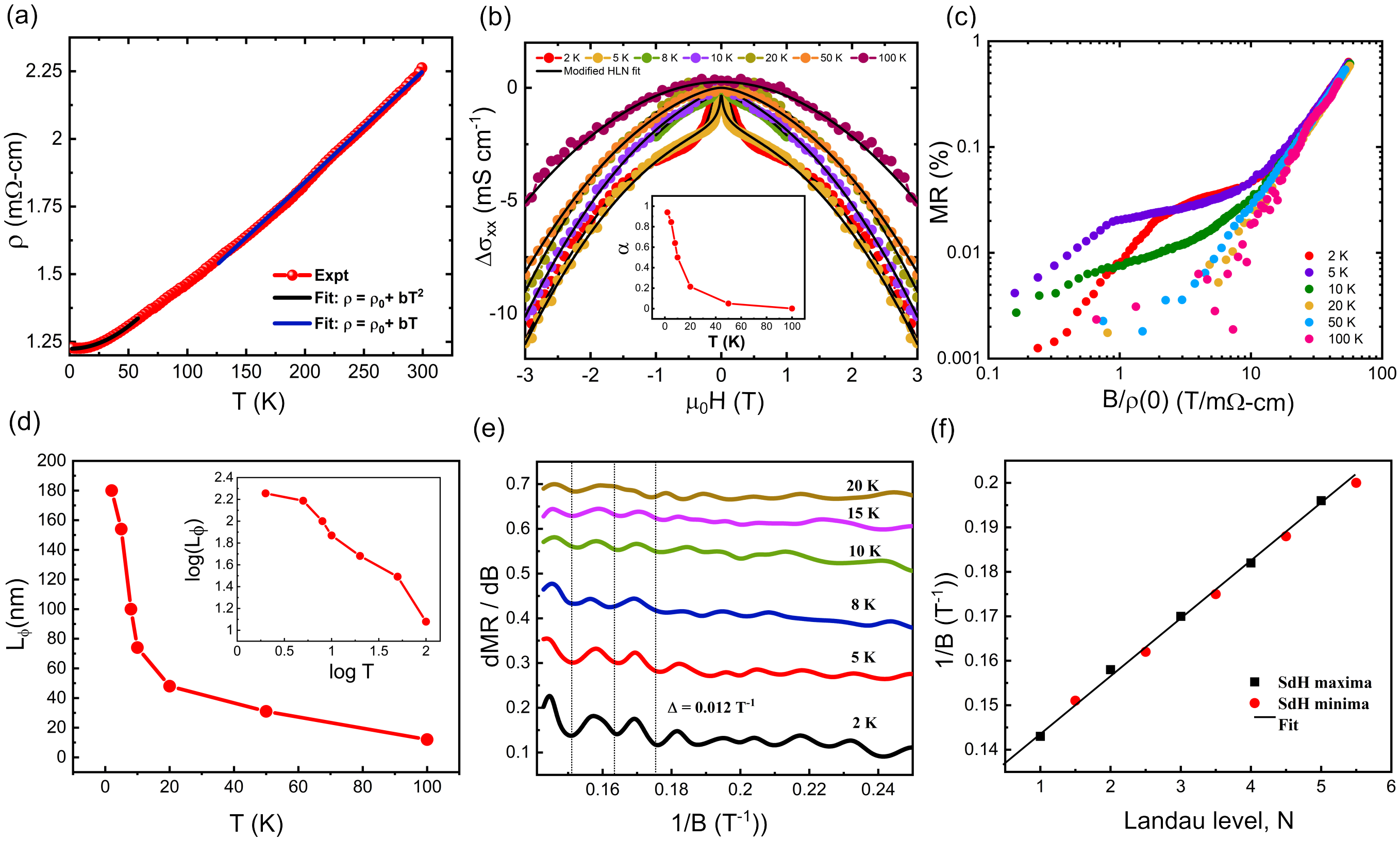}
{\caption{(a) Temperature dependence of the zero-field electrical resistivity $\rho(T)$ of GeSb$_4$Te$_4$. The solid black and green lines represent fits using $y=a+bT^{2}$ and $y=a+bT$, respectively. (b) Magnetoconductivity correction, $\Delta\sigma(B)$, together with the corresponding modified Hikami--Larkin--Nagaoka (HLN) fits (solid lines). The good agreement confirms that the low-field quantum correction originates from WAL. (c) Kohler's rule plot of the MR data as a function of $B/\rho(0)$. The deviation from a universal scaling indicates that the magnetotransport cannot be described by a single scattering process. The inset shows the temperature dependence of the WAL prefactor $\alpha$ extracted from the HLN analysis. (d) Temperature dependence of the phase coherence length, $L_{\phi}$. The inset shows the corresponding $\log L_{\phi}$ versus $\log T$ plot. (e) First derivative of the magnetoresistance, $d(\mathrm{MR})/dB$, plotted as a function of $1/B$, revealing Shubnikov--de Haas (SdH) oscillations. The oscillation amplitude decreases with increasing temperature owing to thermal damping of the Landau levels. Successive curves are vertically offset for clarity. (f) Landau fan diagram constructed from the SdH oscillation extrema. The linear fit yields a nearly nontrivial Berry phase, providing transport evidence for topologically nontrivial electronic states.}}
\end{figure*}

To quantitatively evaluate the quantum interference correction and separate it from the classical orbital contribution, the magnetoconductivity was analyzed using the Hikami--Larkin--Nagaoka (HLN) model supplemented by a quadratic field-dependent term ~\cite{hikami1980spin}. While the original HLN expression successfully captures the low-field quantum correction, it neglects the classical orbital contribution that becomes increasingly important at higher fields. An additional quadratic term was therefore incorporated ~\cite{chen2010, He2011},
\begin{equation}
\Delta\sigma(B) = -\alpha \frac{e^{2}}{2\pi^{2}\hbar} \left[ \psi\left(\frac{1}{2}+\frac{B_{\phi}}{B}\right) - \ln\left(\frac{B_{\phi}}{B}\right) \right] + \beta B^{2},
\end{equation}
Here, $\Delta\sigma(B)=\sigma(B)-\sigma(0)$ denotes the change in magnetoconductivity, $\psi$ denotes the digamma function, $\alpha$ is the WAL prefactor, $B_{\phi}$ is the characteristic phase-coherence field related to the phase coherence length through
\begin{equation}
B_{\phi}=\frac{\hbar}{4eL_{\phi}^{2}},
\end{equation}
and the coefficient $\beta$ accounts for the classical orbital contribution to the magnetoconductivity at higher magnetic fields.

The corresponding fits are shown as solid lines in Fig.~2(b). The modified HLN model reproduces the experimental magnetoconductivity well over the entire fitting range for all investigated temperatures. This agreement indicates that the low-field conductivity correction is predominantly governed by quantum interference effects.
The temperature dependence of the extracted WAL prefactor $\alpha$ is summarized in the inset of Fig.~2(b). At 2 K, $\alpha$ is close to unity, indicating that two independent coherent conducting channels contribute to the quantum interference correction \cite{alpha1, He2011}. With increasing temperature, $\alpha$ gradually decreases, reflecting the progressive suppression of coherent transport by thermal dephasing. Although the HLN analysis does not uniquely identify the microscopic origin of these channels, the observation of $\alpha\approx1$ indicates that the low-temperature transport cannot be described by a single coherent conduction channel.

A more direct measure of the quantum coherence is provided by the phase-coherence length $L_{\phi}$ extracted from the HLN analysis. As shown in Fig.~2(d), $L_{\phi}$ reaches approximately 180 nm at 2 K and decreases monotonically with increasing temperature, indicating the gradual loss of phase coherence due to enhanced inelastic scattering. The relatively large coherence length demonstrates that electrons preserve their quantum phase over hundreds of nanometers, enabling robust quantum interference at low temperatures.

\begin{figure*}[t]
\centering
\includegraphics[width=1\linewidth]{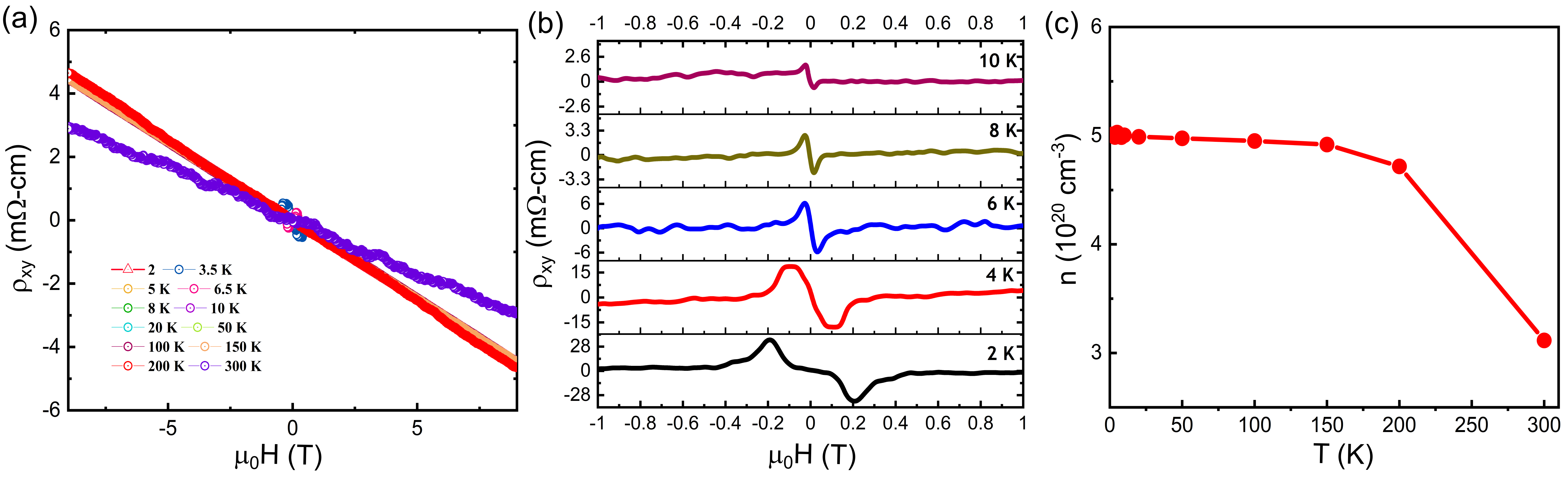}
\caption{(a) Magnetic field dependence of the Hall resistivity ($\rho_{xy}(B)$) measured at temperatures between 2 and 300 K. (b) Enlarged view of the low-field Hall anomaly at selected temperatures (2--10 K). (c) Temperature dependence of the carrier concentration, $n$, estimated from the high-field Hall coefficient using the single-band approximation.}
\end{figure*}

To identify the dominant dephasing mechanism, the temperature dependence of $L_{\phi}$ was fitted using a power-law relation, $L_{\phi}\propto T^{-n}$ \cite{altshuler1982effects, alpha1}, yielding $n=0.62$. This exponent lies close to the value expected for electron--electron interaction-dominated dephasing in low-dimensional diffusive systems within the Altshuler--Aronov--Khmelnytsky framework. Note that the temperature exponent is found to be $n \approx 1/2$ and $\approx 1$ for 2D and 3D electron--electron scattering, respectively \cite{altshuler1982effects,bao2012weak,wang2016thickness, PhysRevB.33.1474}. In our study we find $1/2<n=0.62<3/4$, suggesting that electron--electron interactions dominate the phase decoherence process in GeSb$_4$Te$_4$. The deviation from the ideal 2D and 3D values may reflect finite interlayer coupling or other secondary dephasing processes.

To gain further insight into the electronic structure of the phase-coherent carriers identified from the WAL analysis, we next examine the high-field magnetotransport. Although the oscillatory component is not readily observed in the raw magnetoresistance, it is clearly resolved in the first derivative, $d(\mathrm{MR})/dB$, revealing the presence of Shubnikov--de Haas (SdH) oscillations. To enhance the weak oscillatory component, the first derivative of the magnetoresistance, $d(\mathrm{MR})/dB$, was analyzed, as shown in Fig.~2(e). Pronounced oscillations are observed below approximately 20 K, while their amplitude decreases rapidly with increasing temperature. The strong temperature dependence is characteristic of Shubnikov--de Haas oscillations arising from Landau quantization of the electronic states \cite{sdh}. The energy of the Landau levels lying at the surface of the topological insulator is found to be proportional to $\sqrt{B|N|}$ with $N= 1, 2, 3, ...$, and the intercept $c= 1/2-\Phi_B/2\pi $ where $\Phi_B$ is the Berry phase accumulated around the closed cyclotron orbit   \cite{PhysRevLett.114.186401, PhysRevB.84.035301, PhysRevLett.105.076801, PhysRevB.82.081305}. The oscillation extrema were assigned Landau level indices $|N|$ to construct the Landau fan diagram shown in Fig.~2(f). Linear extrapolation yields an intercept of $c=0.1308 \pm 0.0010$, corresponding to a Berry phase of approximately $0.88\pi$. The nearly nontrivial Berry phase is consistent with charge carriers originating from a topologically nontrivial electronic band~\cite{Mikitik1999}. The SdH analysis complements the WAL results by probing the same phase-coherent electronic system in the high-field regime. While the HLN analysis establishes phase-coherent transport and multichannel quantum interference, the observation of Landau quantization together with the nearly nontrivial Berry phase provides independent evidence for the topologically nontrivial nature of the coherent electronic states. Together, these findings present a consistent picture of quantum-coherent transport in GeSb$_4$Te$_4$. Having established the existence of quantum-coherent transport through WAL and SdH analyses, we next examine whether these carriers give rise to unconventional transverse transport.

This is to note that the WAL is a ultra low-field effect at substantially low-temperature \cite{shi2023quantum} where the quantum interference plays a significant role. As the temperature increases, the quantum phenomena subside with the semiclassical variation, where we find quadratic variation of longitudinal magnetoconductivity in topological insulators. Such a $B^2$-variation can be understood from the Boltzmann semi-classical treatment in topological insulators  \cite{bhardwaj2021observation, PhysRevB.101.041408,nandy2018berry, PhysRevB.107.245141}. The magnetic field breaks the time-reversal symmetry, leading to a non-trivial Berry curvature contribution to the semi-classical conductivity.       
On the other hand, when the magnetic field is substantially high, the Landau level forms at the surface of the material. This is manifested through the gapped-out surface Dirac cone as the time-reversal symmetry is broken \cite{RevModPhys.82.1959, PhysRevB.88.104412, PhysRevB.94.245121, Pournaghavi2025}.

In this strong magnetic field limit, the conductivity grows linearly with the magnetic field as expected in the quantum limit. This characteristic difference as compared to the low-field quadratic variation is clearly observed in Fig. 2 (c). In this case,  the discrete Landau levels repeatedly cross the Fermi energy as the magnetic field is varied leading to  quantum oscillations what is shown in the form of extrema in Fig. 2 (e) for longitudinal magnetoresistivity. With decreasing magnetic field, the Landau levels gradually disappear, and this results in a flattening of the quantum oscillations.  The value of the magnetic field  $B$ around which this crossover takes place increases with decreasing temperature. In other words, these oscillations at high magnetic field diminish as the temperature increases, referring to the deviation from the quantum limit.



\subsection{Unconventional Hall Transport and Carrier Dynamics}	
The magnetic field dependence of the Hall resistivity, $\rho_{xy}(B)$, measured at different temperatures is shown in Fig.~3(a). At all investigated temperatures, the Hall resistivity remains nearly linear at high magnetic fields, indicating that the overall Hall response is dominated by the Drude conductivity. Upon cooling below 20 K, a pronounced low-field anomaly develops around zero magnetic field, leading to a clear deviation from the high-field linear behavior. As evident from the expanded low-field view in Fig.~3(b), the amplitude of this anomaly increases systematically with decreasing temperature and becomes most prominent at 2 K. 

The low-field Hall anomaly is that it emerges over nearly the same magnetic field range as the WAL cusp observed in the magnetoresistance. This correspondence suggests that the low-field Hall anomaly originates from the same phase-coherent transport regime responsible for the WAL effect. The SOC  supposedly plays an important role in this ultra-low magnetic field regime, which is manifested in longitudinal as well as transverse magneto-transport. The geometrical effects associated with the spin degrees of freedom are responsible for such peak-valley behavior of Hall resistivity in ultra-low magnetic fields \cite{yasuda2016geometric,10.1021/acs.nanolett.9b02191}. In particular, this behavior is commonly observed in various heterostructures involving a ferromagnet and a topological insulator. In the present case, the ultra-low magnetic field effectively acts like a proximitized ferromagnet.
This introduces a geometrical effect which is mediated by the SOC present in the material.   In this limit, the spin orientations are controlled by the complex interplay between SOC and field-induced spin canting. Spins can be organized in such a manner that a non-collinear spin texture is formed and effectively replacing the effect of the Dzyaloshinskii–Moriya interaction (DMI). Such spin texture, producing a finite spin chirality factor, can be caused by the 
termination profile of the sample. Note that  DMI could lead to spin canting. In the present context, the termination profile could play the role of an effective DMI  and cause the non-collinear spin texture possibly leading to skyrmions \cite{MUKHERJEE2025173036,sadhukhan2025engineering}. This eventually results in a topological Hall signal in the ultra-low-field limit \cite{li2021topological, PhysRevB.91.235437, jena2026topological}.

On the other hand, the high-field Hall response remains essentially linear. The additional low-field contribution cannot be captured by a simple two-band Hall description, indicating the emergence of an additional transport contribution in the phase-coherent regime. To examine whether this anomaly is associated with changes in carrier concentration, the carrier density extracted from the high-field Hall coefficient is shown in Fig. 3(c). The carrier density was estimated from the high-field Hall coefficient using the single-band relation,
$n=\frac{1}{eR_H}$. The carrier density remains nearly constant over a wide temperature range, exhibiting only a modest reduction at room temperature. The absence of a substantial change in carrier density indicates that the pronounced evolution of the low-field Hall response cannot be explained solely by variations in carrier concentration. Thus, pointing instead to an additional low-field transport contribution. To further investigate the anisotropic nature of charge transport, angle-dependent magnetotransport measurements were performed.

\begin{figure*}[t]
\centering
\includegraphics[width=1\linewidth]{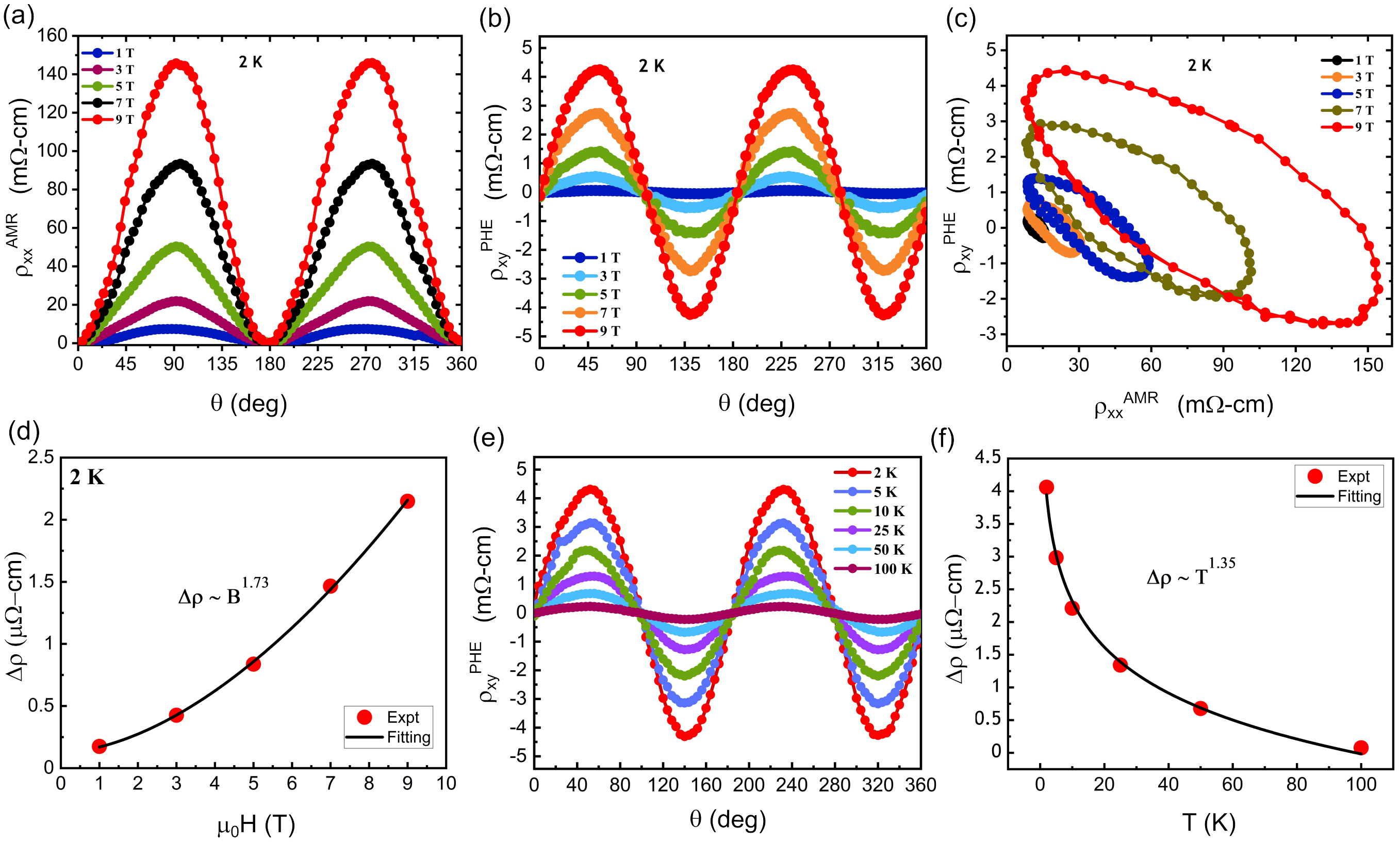}
\caption{Angle-dependent magnetotransport and planar Hall effect (PHE) in GeSb$_4$Te$_4$. (a) Angular dependence of the anisotropic magnetoresistance (AMR), $\rho_{xx}^{\rm AMR}$, measured at 2 K under magnetic fields ranging from 1 to 9 T, exhibiting the characteristic twofold symmetry with increasing modulation amplitude at higher magnetic fields. (b) Corresponding planar Hall resistivity, $\rho_{xy}^{\rm PHE}$, as a function of the in-plane magnetic-field angle at 2 K, showing the expected sinusoidal variation with a period of $180^\circ$. (c) Parametric plot of $\rho_{xy}^{\rm PHE}$ versus $\rho_{xx}^{\rm AMR}$ for different magnetic fields, illustrating the characteristic closed-loop trajectories arising from the intrinsic correlation between AMR and PHE. (d) Magnetic-field dependence of the planar Hall resistivity amplitude, $\Delta\rho$, at 2 K. The solid line represents a power-law fit, yielding $\Delta\rho \propto B^{1.73}$. (e) Angular dependence of $\rho_{xy}^{\rm PHE}$ measured at various temperatures under a fixed magnetic field of 9 T, demonstrating the progressive suppression of the PHE amplitude with increasing temperature while preserving the angular symmetry. (f) Temperature dependence of the planar Hall resistivity amplitude, $\Delta\rho$, extracted from panel (e). The solid curve represents a power-law fit, $\Delta\rho \propto T^{-1.35}$, indicating the gradual weakening of the planar Hall response at elevated temperatures.
}
\end{figure*}

\subsection{Angle-Dependent Magnetotransport}
To probe the anisotropic electronic transport in GeSb$_4$Te$_4$, angle-dependent magnetoresistance (AMR) and planar Hall effect (PHE) measurements were performed by rotating the magnetic field within the sample plane while maintaining a fixed current direction. The angular evolution of the longitudinal and transverse resistivities under different magnetic fields and temperatures is summarized in Fig.~4, providing direct insight into the anisotropic magnetotransport arising from the in-plane field orientation.
Fig~4(a) shows the angular dependence of the longitudinal resistivity, $\rho_{xx}^{\mathrm{AMR}}$, measured at 2 K under magnetic fields ranging from 1 to 9 T. The AMR exhibits a robust two-fold (180$^\circ$) angular periodicity throughout the entire magnetic-field range, with the resistivity varying periodically as the magnetic field is rotated within the sample plane. While the angular periodicity remains unchanged, the modulation amplitude increases systematically with increasing magnetic field, demonstrating a progressively stronger anisotropic transport response at higher fields. The corresponding planar Hall resistivity, $\rho_{xy}^{\mathrm{PHE}}$, measured under identical experimental conditions, is presented in Fig.~4(b). The PHE displays a well-defined sinusoidal angular dependence with a periodicity of 180$^\circ$, consistent with the characteristic angular behavior expected for the PHE under in-plane magnetic-field rotation. Similar to the AMR, the magnitude of the PHE increases continuously with increasing magnetic field while preserving its angular profile, demonstrating that both longitudinal and transverse transport exhibit a common field-induced anisotropic response. Note that  PHE in a topological insulator is already studied where Hall and longitudinal conductivities vary as $\sin (2 \theta)$ and $\cos^2 (\theta)$, respectively, where $\theta$ denotes the angle between the electric and magnetic fields \cite{bhardwaj2021observation, PhysRevB.101.041408,nandy2018berry, PhysRevB.107.245141,bhardwaj2021observation,taskin2017planar}. We observe a similar response in the Hall and longitudinal resistivities indicating the Berry curvature-mediated response of the topological insulator under the application of a magnetic field. However, there exist finite phase off-set $\phi_{1,2}$ in the resistivity profiles leading to $\cos^2 (\theta + \phi_1)$ and  $\sin (2 \theta+ \phi_2)$ variations in Figs. 4 (a,b), respectively. Interestingly, the planar Hall resistivity can become negative while longitudinal resistivity is always positive for a topological insulator.  Note that in the Weyl semimetal, the chiral anomaly causes a similar angular dependence of the magneto-conductivities \cite{PhysRevLett.119.176804, PhysRevB.107.L081110,nag2021magneto,rkr4-p5n4}.

The intrinsic relationship between the AMR and PHE is further illustrated by the parametric plot of $\rho_{xy}^{\mathrm{PHE}}$ versus $\rho_{xx}^{\mathrm{AMR}}$ shown in Fig.~4(c). The closed trajectories obtained at different magnetic fields arise from the simultaneous but complementary angular evolution of the longitudinal and transverse resistivities and become progressively larger with increasing magnetic field. The preservation of the characteristic trajectory shape across the entire field range confirms that the AMR and PHE originate from the same underlying anisotropic resistivity tensor, while the increasing loop size reflects the strengthening of the anisotropic magnetotransport response. To quantify the field dependence of the anisotropic transport, the planar Hall resistivity amplitude, $\Delta\rho$, extracted from the angular dependence of the PHE, is plotted as a function of magnetic field in Fig.~4(d). The amplitude increases monotonically with field and follows a power-law dependence, $\Delta\rho \propto B^{1.73}$, demonstrating a pronounced enhancement of the anisotropic transport response under stronger magnetic fields. This closely follows the quadratic variation of longitudinal magneto-conductivity as discussed in Sec. 3.2, indicating the Berry curvature-mediated transport. The temperature evolution of the PHE measured under a fixed magnetic field of 9 T is shown in Fig.~4(e). Although the characteristic sinusoidal angular dependence is preserved over the entire temperature range investigated, the PHE amplitude decreases progressively with increasing temperature. The extracted amplitude, plotted in Fig.~4(f), follows a power-law dependence of $\Delta\rho \propto T^{-1.35}$, indicating a gradual suppression of the anisotropic transport response at elevated temperatures while preserving its characteristic angular symmetry. The decrease in the magnitude of the resistivity is connected with a reduction of the Berry curvature effect when the temperature increases.

The low-temperature electronic behaviour of GeSb$_4$Te$_4$ emerges from the interplay between its layered crystal architecture and spin--orbit-coupled electronic structure, giving rise to a range of closely connected transport phenomena. The high crystalline quality established by XRD together with the atomically ordered surface observed by STM confirms that the measured transport characteristics are intrinsic to the material. Within this structurally ordered framework, the signatures of long phase-coherent transport, a nearly nontrivial Berry phase, an unconventional low-field Hall response, and pronounced anisotropic magnetotransport collectively converge towards electronic transport signatures that are commonly observed in topological insulators. Although these measurements probe different transport regimes, they consistently indicate that quantum interference, coherent carrier dynamics, and anisotropic charge transport are intimately linked manifestations of the same underlying electronic structure. Taken together, these complementary observations establish GeSb$_4$Te$_4$ as a layered spin--orbit-coupled system exhibiting rich low-temperature quantum transport.

Within the Ge--Sb--Te family, research has traditionally focused on phase-change functionality and thermoelectric performance, while comparatively little attention has been devoted to understanding their low-temperature electronic transport. In this context, GeSb$_4$Te$_4$ is particularly interesting because its crystal structure differs from that of GeSb$_2$Te$_4$ through the insertion of an additional Sb bilayer between adjacent GeSb$_2$Te$_2$ septuple layers. This modified stacking sequence introduces an additional structural degree of freedom that is expected to influence the interlayer electronic coupling and the resulting transport anisotropy while preserving the spin--orbit-coupled electronic character of the Ge--Sb--Te system. The simultaneous observation of robust quantum interference, Dirac-like carrier dynamics, an unconventional Hall response, and anisotropic magnetotransport therefore suggests that even subtle modifications of the layered crystal architecture can significantly influence the resulting electronic transport. These findings highlight the close relationship between crystal structure and electronic behaviour, emphasizing the importance of structural engineering in tailoring the transport properties of layered chalcogenides.

The significance of the present work extends beyond the observation of individual transport phenomena. Instead, the complementary structural and magnetotransport measurements collectively demonstrate how modifications of the layered crystal architecture influence the low-temperature electronic behaviour of GeSb$_4$Te$_4$. The combined evidence suggests that the insertion of the additional Sb bilayer provides a structural handle for tuning the electronic transport landscape within the Ge--Sb--Te family by modifying the interlayer structural framework. More broadly, these findings establish GeSb$_4$Te$_4$ as a valuable platform for exploring structure--property relationships in spin--orbit-coupled layered chalcogenides and motivate future spectroscopic and theoretical investigations aimed at elucidating the microscopic role of the Sb bilayer in shaping its electronic structure.


\section{Theoretical Understandings}

\subsection{Computational details}

\par The electronic properties of GeSb$_4$Te$_4$ were investigated within
density functional theory (DFT) using the full-potential local-orbital
(FPLO) method~\cite{Koepernik1999,Opahle1999}. The exchange--correlation
energy was described using the Perdew-- Burke-- Ernzerhof (PBE)
parameterization of the generalized gradient approximation
(GGA)~\cite{Perdew1996}. The calculations were based on the
experimentally reported crystal structure of GeSb$_4$Te$_4$ ~\cite{structure}. A
triclinic $P1$ representation was employed, with lattice parameters
$a=b=4.33424947$~\AA\ and $c=17.367316$~\AA, and interaxial angles
$\alpha=\beta=90^\circ$ and $\gamma=120^\circ$. The primitive cell
contains nine atoms, consisting of one Ge, four Sb, and four Te atoms.
The atomic coordinates were kept unchanged during all subsequent
electronic-structure calculations. The calculations were carried out in a spin-polarized framework with
the spin-quantization direction chosen along $[0\,0\,1]$.
Electronic structures were obtained both without and with spin-orbit coupling (SOC) limit. Brillouin-zone integrations were performed using a
$12\times12\times12$ Monkhorst-Pack mesh. The self-consistent-field
procedure was allowed to proceed for up to 200 iterations, with
convergence controlled through both the total-energy and density-matrix
changes. The calculations were considered converged when the total
energy variation was smaller than $10^{-8}$~Ha and the corresponding
density-matrix variation was below $10^{-6}$ electrons.

\par To analyze the electronic structure in terms of a localized
tight-binding representation, Wannier functions were constructed using
the PYFPLO Wannier-tools interface of FPLO ~\cite{Koepernik2016}. The Wannier functions were generated by projecting the relevant atomic orbitals onto localized
Wannier states. For Ge, the $3d$, $4s$, and $4p$ orbitals were included
in the projection, while the $4d$, $5s$, and $5p$ orbitals were included
for both Sb and Te. This projection results in a basis of 81 Wannier functions for the scalar-relativistic calculation without SOC. When SOC is included, the spin degree of
freedom doubles the size of the basis, resulting in 162 Wannier
functions. The resulting Wannier tight-binding Hamiltonians is used to investigate topological properties in GeSb$_4$Te$_4$.

\subsection{Electronic structure}

\begin{figure*}  
\includegraphics[width=0.9\textwidth,angle=0]{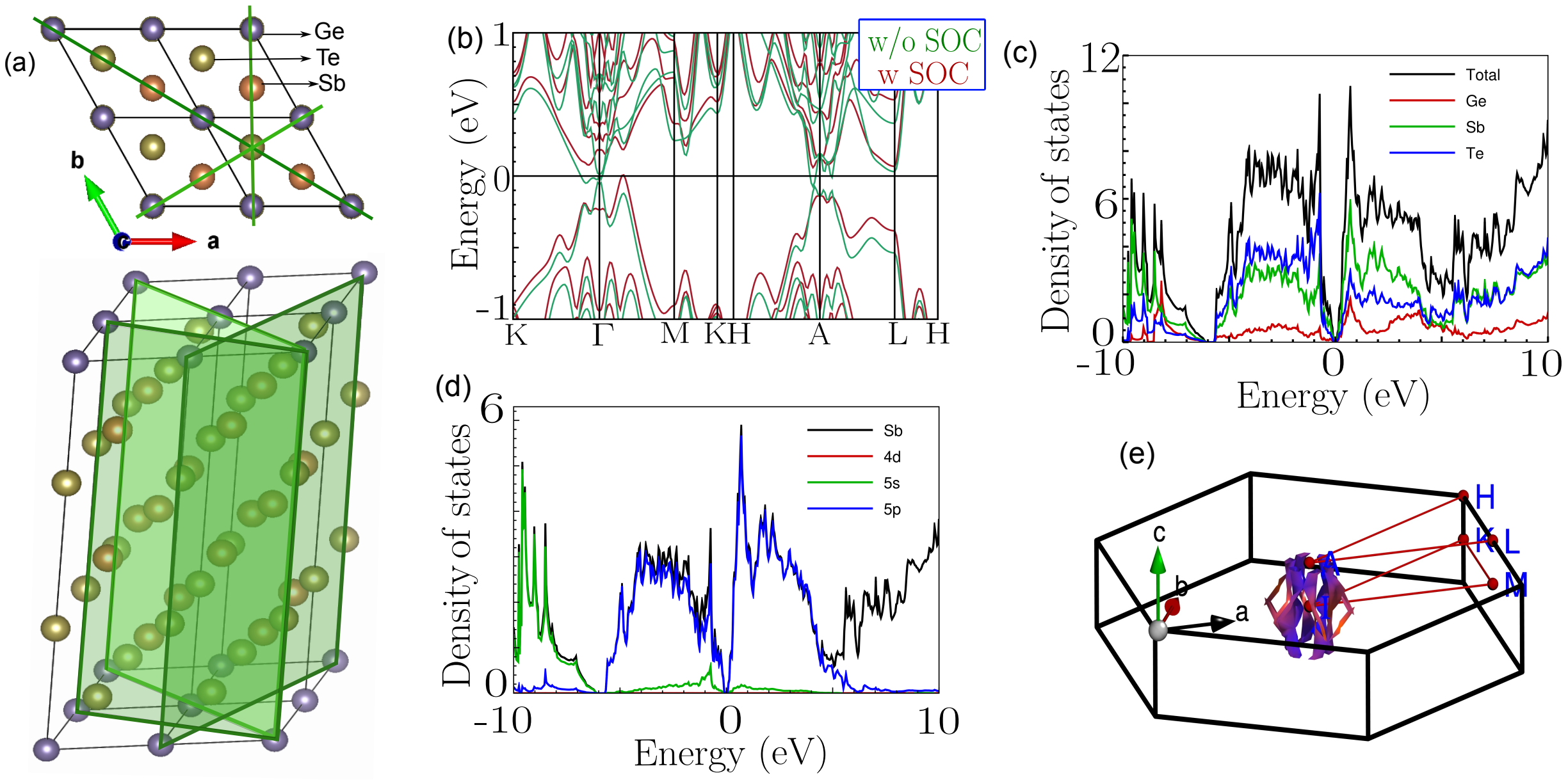} 
\caption{(a) Crystal structure of GeSb$_4$Te$_4$, illustrating the three mirror planes, represented by green lines in the top panel and shaded regions in the bottom panel. (b) Band structure without and with spin-orbit coupling (SOC), (c)-(d) total and orbital projected density of states for atoms with SOC, (e) three-dimensional bulk  Fermi surface without SOC.}
\label{Fig_5} 
\end{figure*}

\par Figure \ref{Fig_5}(a) illustrates the crystal structure of GeSb$_4$Te$_4$, with the corresponding mirror planes highlighted. Figures \ref{Fig_5}(b)–(d) present the electronic band structures and corresponding density of states (DOS), revealing the semi-metallic nature of the material. In the absence of spin–orbit coupling (SOC), the electronic structure exhibits small hole pockets around the $\Gamma$ and $A$ points of the Brillouin zone (BZ). Upon inclusion of SOC, a small electron pocket emerges along the $\Gamma$–$M$ direction, indicating a subtle modification of the Fermi surface. The orbital-resolved DOS further reveals that the electronic states near the Fermi level are predominantly contributed by the Sb-$5p$ and Te-$5p$ orbitals associated with the layered structure, whereas the contribution from Ge orbitals is comparatively negligible. This ensures that Sb and Te layers play the vital role in controlling electronic and transport properties in GeSb$_4$Te$_4$. Figure \ref{Fig_5}(e) presents the three-dimensional bulk Fermi surface in the absence of SOC, illustrating the characteristic Fermi pockets associated with the semimetallic electronic structure.

\subsection{Characterization of dual topology}

\par
\begin{figure*}  
\includegraphics[width=0.9\textwidth,angle=0]{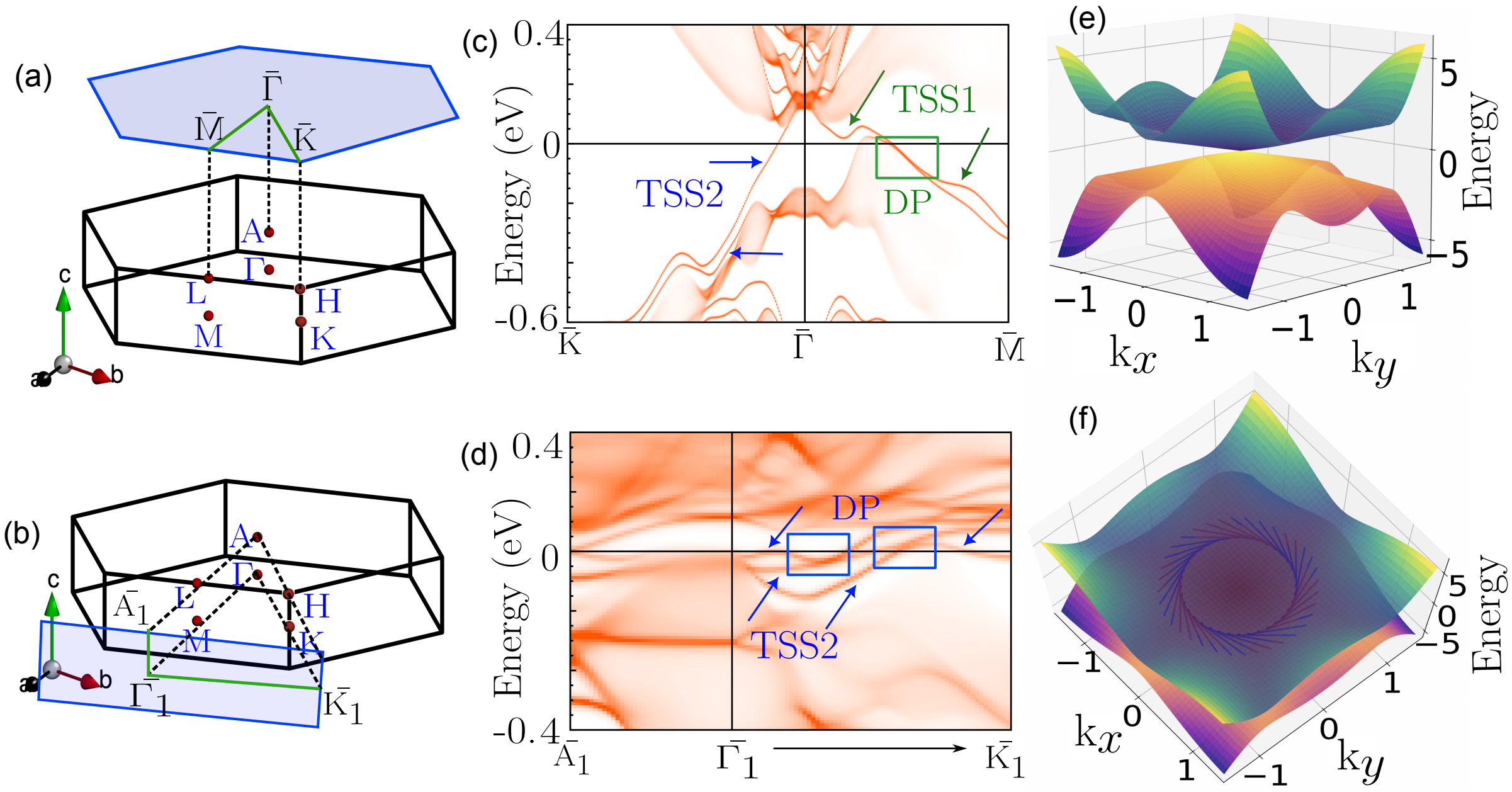} 
\caption{(a)-(b)Bulk and surface Brillouin zones (BZ) of GeSb$_4$Te$_4$. 
The time-reversal-invariant momenta (TRIM) are highlighted by red circles, while the points belonging to the surface BZ are denoted by overlines and highlighted in blue shades. (c)-(d) spectral energy density in semi-infinite slab geometry projected on the [001] and [100] planes, showing two types of Dirac crossings and topological surface states (TSS1 and TSS2). (e) Warped surface Dirac cone and (f) spin-momentum locking from model Hamiltonian calculations.}
\label{Fig_6} 
\end{figure*}

 To establish the topological character of GeSb$_4$Te$_4$, we calculated the $Z_2$ topological invariants using the Wannier-center evolution method implemented in FPLO \cite{klaus99, fplo_web}. The calculations were performed both without and with SOC. In the absence of SOC, the $Z_2$ indices are $(0;000)$. With SOC, they become $(1;000)$ ($\gamma;\gamma_1\gamma_2\gamma_3$). This change indicates a SOC-driven topological phase transition from a trivial insulator to a strong $Z_2$ topological insulator \cite{PhysRevB.106.125112}. Figures \ref{Fig_6}(a)-(b) display bulk and surface BZs along with bulk and surface time-reversal-invariant momenta (TRIM) points.

\par The surface electronic structure further elucidates the topological character of GeSb$_4$Te$_4$. To investigate the topological surface states, we calculated the surface spectral functions using the Green's-function method implemented in PYFPLO \cite{fplo_web}. The tight-binding Hamiltonian was constructed using maximally projected Wannier functions, as described in the Computational Details section. Figures \ref{Fig_6}(c) and \ref{Fig_6}(d) show the calculated surface spectral functions for the [001] and [100] surfaces, respectively with Te terminated structure of GeSb$_4$Te$_4$. For the [001] surface, a Dirac-like crossing is observed along the $\bar{\Gamma}-\bar{M}$ direction, whereas the [100] surface exhibits two distinct Dirac-like crossings along the $\bar{\Gamma}_1-\bar{K}_1$ direction. These surface states connect the bulk valence and conduction bands, forming topological surface states (TSSs). Notably, the two crossings on the [100] surface exhibit a double-Dirac-like feature, consistent with the presence of mirror-symmetry-protected surface states, as shown in Fig. \ref{Fig_6}(d). A similar signature of dual topology was theoretically found previously \cite{PhysRevMaterials.3.074202}.

\par The distinct characteristics of the surface states along these crystallographic directions provide evidence for the coexistence of strong $Z_2$ and topological crystalline insulating (TCI) phases in GeSb$_4$Te$_4$. Specifically, the Dirac-like crossing along the $\bar{\Gamma}-\bar{M}$ direction on the [001] surface is consistent with a strong $Z_2$ topological insulating phase, protected by time-reversal symmetry \cite{Zhang2009-yu}. In contrast, the double-Dirac-like surface-state crossing along the $\bar{\Gamma}_1-\bar{K}_1$ direction on the [100] surface is associated with the TCI phase, in which the surface states are protected by crystalline mirror symmetries \cite{PhysRevMaterials.9.014201}. Thus, the calculated surface spectral functions establish the complementary roles of time-reversal and mirror symmetries in protecting the topological surface states of GeSb$_4$Te$_4$, highlighting its dual topological character.

\subsection{Model calculations for surface Dirac Hamiltonian with cubic warping}

\par  In order to understand the dual topological features, caused by time-reversal symmetry and mirror symmetry, we consider a minimal low-energy model. It has been shown that one surface can have only one Dirac cone, bearing the signature of strong topology, while the other mirror-symmetric surface hosts two Dirac cones allowing the additional Dirac cone for the mirror symmetry. We, therefore,  consider a two-dimensional surface Dirac Hamiltonian with a cubic momentum-dependent warping term, given by \cite{PhysRevB.89.165420, PhysRevLett.103.266801, PhysRevB.84.121401, PhysRevB.107.245141}
\begin{equation}
H(\mathbf{k}) =
v(k_x\sigma_y-k_y\sigma_x)
+\lambda(k_x^3-3k_xk_y^2)\sigma_z
\label{eq:hamiltonian}
\end{equation} Here, $v$ is the Dirac velocity, $\lambda$ represents
the strength of the cubic warping, and
$\sigma_{x,y,z}$ are the Pauli matrices describing
the pseudo-spin degrees of freedom. The first term describes
an ideal surface Dirac cone with helical
spin-momentum locking, while the second term with $\lambda$ causes anisotropic deformation of the Dirac cone and could lead to a finite out-of-plane pseudo-spin component. One can consider $\sigma$ as the physical spin degree of freedom \cite{PhysRevLett.103.266801}. In that case, the planar spin-momentum locking will have to be modified with the out-of-plane spin polarization. The dispersion and spin-momentum locking, associated with the surface Hamiltonian in Eq. (\ref{eq:hamiltonian}) are shown in Figs. \ref{Fig_6} (e,f), respectively. This term captures the interplay between SOC and weak magnetic field where $\lambda$ denotes the strength of the magnetic field. The warping term does not gap out the Dirac cone at  $\mathbf{k}=0$, ensuring the helical feature of the surface modes in the topological insulator.  Since the energy
depends on the square of the warping contribution,
the energy dispersion exhibits sixfold angular
anisotropy. The cubic warping term therefore modifies the
ideal isotropic Dirac cone and generates an
anisotropic surface-state dispersion. The Fermi surface turns from a circular to a hexagonal one due to the warping term.

The above surface Hamiltonian preserves time-reversal symmetry and mirror symmetry, generated by the operators $\mathcal{T}=i\sigma_y K$ and $M_{yz}=i\sigma_x$, respectively, where $K$ denotes the complex conjugation. One can find that $\mathcal{T}H(\mathbf{k})\mathcal{T}^{-1}
=H(-\mathbf{k})$ and $M_{yz}H(k_x,k_y)M_{yz}^{-1}
= H(-k_x,k_y)$. The mirror-invariant planes could be $k_x=0$ and $k_x=\pi$. This symmetry protection confirms that the   Dirac cone remains unaltered.    There exist transport studies investigating the role of trigonal warping \cite{PhysRevB.84.155440, adroguer2012diffusion, PhysRevB.97.075421, PhysRevB.97.075421, PhysRevResearch.3.L012006}.  The above surface Hamiltonian can be relevant to explain the low-field transport signature where there exist quantum corrections in the WAL. In the intermediate field, Berry curvature comes into play. At the surface, the above minimal model in the presence of a finite $\sigma_z$ warping term can be valid, leading to a finite Berry curvature. This Berry curvature can influence the transport property, leading to the quadratic variation of magneto-conductivity and angular dependence of the planar Hall coefficients.  However, there exists a bulk contribution to  Berry curvature and band velocity in this regime of magnetic field.  Since the experimental findings are based on the bulk measurement, it is difficult to distinguish between the surface and bulk contributions. The semimetal nature of the bulk bands may not be modified, thus allowing for the semi-classical Boltzmann transport framework to explain the experimental finding \cite{PhysRevB.97.075421, PhysRevB.97.075421, PhysRevResearch.3.L012006}. One can comment that bulk and surface Berry curvature and velocity both contribute to the transport. 
In the strong magnetic field, the gapless Dirac cone gets gapped out, yielding the Landau level on the surface of the Hamiltonian. The trigonal warping $\sigma_z$ term 
can be transformed into a Zeeman term, which causes a gap to appear in the surface spectrum. The Hamiltonian can given by $H(\mathbf{k}) =
v(k_x\sigma_y-k_y\sigma_x)
+B \sigma_z
$ where the magnetic field  introduces a vector potential ${\textbf A}=(0,Bx,0)$ that couples with the Bloch momentum. In particular,  incorporating the vector potential into the canonical momentum with the transformation  $ (\Pi_{x}, \Pi_y)=(k_x, k_y-eBx)$, the Hamiltonian acquires the form    
$H=v_F 
\begin{pmatrix}
        0 & \Pi_y+i\Pi_x\\
        \Pi_y-i\Pi_x & 0
\end{pmatrix}$, with $\Pi_x-i\Pi_y=\frac{\sqrt{2}\hbar}{\ell_B}a, \Pi_x+i\Pi_y=\frac{\sqrt{2}\hbar}{\ell_B}a^\dagger$. The Landau levels can be obtained from the Hamiltonian 
$H=i\hbar\omega_D
\begin{pmatrix}
      0&a\\
    -a^\dagger&0
\end{pmatrix}$ with $\omega_D=\sqrt{2} v_F/l_B$. The
energy of the Landau levels is given by $\sqrt{Bn}$ with $n=1,2,...$. Therefore, the gapped surface Hamiltonian can explain the transport signature in the high magnetic field limit. 
On the other hand,  the bulk semi-metallic behavior possibly does not get retained in such a high magnetic field. This gap opening in the bulk band can be understood from a bulk Zeeman field. Similar to the previous intermediate magnetic field, the transport signatures are averaged over bulk and surface. The role of surface Landau levels and bulk gapped bands is very important to determine the transport properties.



\section{Analysis of transport phenomena:  theoretical understanding derived from the experimental evidence}

GeSb$_4$Te$_4$ hosts dual topological features \cite{BosnarTheory} where there exist surface modes protected by time-reversal and mirror symmetries. The bilayer and septuple-layer cuts both show the existence of a surface Dirac cone in the presence of SOC. Note that both of the above symmetries can lead to surface Dirac cone as evident from the band structure under slab geometry. On the other hand, the bulk spectrum is expected to exhibit a gap, leading to the fact that the transport behavior is majorly controlled by the surface Dirac cone.  We discuss the above features extensively in the following Sec. 4. Now coming to the transport characteristics in 
the ultra-low, low and high magnetic field regimes, we can clearly notice the effect of dual topology. In the ultra-low
magnetic field region, the field does not penetrate into the bulk and can be thought of as yielding a proximity effect to the surface of the material. As a result, a non-collinear spin texture can be induced due to an interplay between the SOC, magnetic field, and the termination profile of the surface.  The surface termination hampers the crystalline symmetry and can possibly lead to a local magnetic moment. This adequately captures the effect of DMI, which leads to spin canting.  This can result in peak-valley profile of the 
Hall response at low temperatures. On the other hand, the spin-momentum locking around the Dirac point can also be altered in this regime which could potentially lead to destructive quantum interference between multiple trajectories and eventually steer the WAL phenomena at low temperatures. The time-reversal symmetry-preserving nature of the dual topological phase is manifested through the WAL in the longitudinal response.  The mirror symmetry-preserving nature of the dual topological phase can be observed from the Hall response on the mirror plane. The Hall response is finite on the $xy$ plane, suggesting the existence of a mirror plane that has a finite projection on the $xy$ plane. Therefore, the dual topological features are effectively visible in the transport characteristics.

In the intermediate-field regime with $eBv_F^2 \ll E^2_F$,  the magnetic field could possibly penetrate into the bulk, which results in non-trivial Berry curvature ${\bm \Omega}$, such that ${\bm \Omega}(-{\bm k}) \ne -{\bm \Omega}({\bm k})$ where ${\bm k}$ denotes the band momentum.  This in turn leads to magnetoconductivity that could be explained by the semi-classical Boltzmann theory even when the temperature is relatively large. The effect of SOC is substantially suppressed here as compared to the previous case. There exists a non-linear growth of longitudinal MR on the positive side which is in accordance with the magneto-transport characteristics of a topological insulator. On the other hand, the quadratic variation of longitudinal magneto-conductivity is a direct signature of the Berry curvature effect and can be explained by ${\bm B}({\bm B}. {\bm E})({\bm v}. {\bm \Omega})^2$ term in the semi-classical analysis where ${\bm v}$ denotes the band velocity.  The angular profiles are also caused by the above term, from which $\cos^2\theta$ and $ \sin (2\theta)$ functionalities of the longitudinal and Hall parts, respectively, can be easily anticipated \cite{Taskin2017}. The increasing nature of the amplitude with the magnetic field is directly proportional to the enhanced Berry curvature. This regime carries the signature of the magnetic field-induced Berry curvature. The topological insulator sector of dual topology is primarily active here. However, the mirror symmetry imposes further constraints on Berry curvature which could lead to a slight deviation from the above angular profile. This can provide phase-shifted $\cos^2(\theta+\phi_1)$ and $ \sin (2\theta+\phi_2)$ profiles in the longitudinal and Hall resistivities, respectively. Therefore, the mirror Chern phase is most likely to be responsible for the phase-shifted behavior.

In the strong magnetic field region where the magnetic field penetrates into the bulk completely, resulting in the formation of Landau levels. The Landau level physics can be experienced when the temperature is sufficiently low compared to the Landau level spacing, i.e., $ T \ll  v_F \sqrt{\hbar eB}/k_B$.  The growth profile of longitudinal MR and Hall resistivity would change from quadratic to linear in this regime. This refers to the fact that Berry curvature-mediated effects subside while the bulk dispersion of the material changes in the presence of a strong magnetic field. 
The surface Dirac cone, protected by mirror and time-reversal symmetries, becomes gapped out when the dispersionless flat Landau levels emerge at the surface. Therefore, it is difficult to distinguish the transport signatures coming from the symmetry-protected topological phase and the time-reversal symmetry-protected topological phase. In this strong magnetic field, the Landau levels determine the transport properties which lead to quantum oscillations at low temperatures.


\section{Conclusions}

In summary, we have carried out a comprehensive structural, electronic and low-temperature magnetotransport investigation of GeSb$_4$Te$_4$ single crystals. High-resolution XRD  establish the high crystalline quality of the single crystal. STM reveal an atomically ordered Te-terminated surface with a well-defined hexagonal atomic arrangement. Thus, providing the structural foundation for its intrinsic transport properties. Magnetotransport measurements reveal robust weak antilocalization, a nearly nontrivial Berry phase extracted from Shubnikov--de Haas oscillations, an unconventional low-field Hall response and pronounced anisotropic magnetotransport. First-principles calculations reveal a nontrivial strong $\mathbb{Z}_2$ invariant and a nonzero mirror Chern number. The calculated surface electronic structure further reveals multiple Dirac-like surface states with distinct dispersions, including warped Dirac cones and spin--momentum locking. The effective model Hamiltonian provides additional insight into the symmetry characteristics of these surface states. Together, the experimental and theoretical findings offer a broader understanding of the relationship between electronic topology and field-dependent transport in GeSb$_4$Te$_4$.

\section{ACKNOWLEDGMENTS}
N.F. acknowledges the Department of Science and Technology (DST), Govt. of India, for providing INSPIRE fellowship. This work was supported by ANRF Core Research Grant (CRG/2023/008193), Government of India. SM acknowledge partial support from the DST-funded project 'CONCEPT' under the National Programme on Nano Science and Technology program (DST/NM/QM-10/2019), Government of India. BS  thanks the Prime Minister’s Early
Career Research Grant (PMECRG) under the Anusandhan National Research Foundation (ANRF/ECRG/2024/005021/PMS). TN acknowledges the Advanced Research
Grant (ARG) from the Anusandhan National Research Foundation Grant No. ANRF/ARG/2025/003163/PS.

\bibliographystyle{apsrev4-2}
\bibliographystyle{unsrt}
\bibliography{references}

\end{document}